\documentclass[11pt,a4paper]{article}

\usepackage[utf8]{inputenc}
\usepackage[T1]{fontenc}
\usepackage{newtxtext,newtxmath}
\usepackage[margin=2.5cm]{geometry}
\usepackage{amsmath}
\usepackage{graphicx}
\usepackage{booktabs,tabularx,makecell,multirow}
\usepackage{nicefrac}
\usepackage{xcolor}
\usepackage[font=small]{caption}
\usepackage[numbers,sort&compress]{natbib}
\usepackage{xurl}
\usepackage[colorlinks=true,linkcolor=blue!50!black,citecolor=blue!50!black,urlcolor=blue!50!black]{hyperref}
\usepackage{cleveref}
\crefname{figure}{Fig.}{Figs.}
\Crefname{figure}{Fig.}{Figs.}
\crefname{table}{Tab.}{Tabs.}
\Crefname{table}{Tab.}{Tabs.}
\crefname{appendix}{Section}{Sections}
\Crefname{appendix}{Section}{Sections}

\newcolumntype{C}{>{\centering\arraybackslash}X}
\newcolumntype{Y}{>{\centering\arraybackslash}X}
\newcolumntype{R}{>{\raggedleft\arraybackslash}X}
\newcolumntype{L}{>{\raggedright\arraybackslash}X}

\title{Exploring AI Methods from Equation Discovery for Characterizing Drop Friction}

\author{%
Jannis Brugger\textsuperscript{1,2,*},
Yassin Riyazi\textsuperscript{1,3},
Sajjad Shumaly\textsuperscript{3},
Leonard Ries\textsuperscript{3},
Xiaomei Li\textsuperscript{3,4},
Mira Mezini\textsuperscript{1,2,5},\\
Hans-J\"urgen Butt\textsuperscript{3},
Stefan Kramer\textsuperscript{6},
R\"udiger Berger\textsuperscript{3,*}\\[2ex]
{\small
\textsuperscript{1}TU Darmstadt, Darmstadt, Germany \quad
\textsuperscript{2}hessian.AI, Darmstadt, Germany}\\
{\small
\textsuperscript{3}MPI for Polymer Research, Mainz, Germany \quad
\textsuperscript{4}South China University of Technology, Guangzhou, China}\\
{\small
\textsuperscript{5}ATHENE, Darmstadt, Germany \quad
\textsuperscript{6}JGU Mainz, Mainz, Germany}\\[1ex]
{\small \textsuperscript{*}Corresponding authors:
\href{mailto:jannis.brugger@tu-darmstadt.de}{jannis.brugger@tu-darmstadt.de},
\href{mailto:berger@mpip-mainz.mpg.de}{berger@mpip-mainz.mpg.de}}%
}
\date{}

\begin{document}

\maketitle

\begin{abstract}
The force required to slide a drop over a surface is important in many everyday phenomena and technical applications. Therefore, it is desirable to have equations that describe drop friction. Here we explore the potential of equation discovery to describe the frictional force acting on liquid drops sliding down a tilted plate, $F_f$. Equation discovery is an automated AI method that can search for the most simple equation in an unbiased way. As input parameters for the equation-discovery model we used drop velocity, velocity-dependent contact angles, drop widths $w$, lengths $d$, and the height of the averaged geometric center point of the drops. Additionally, the liquids and surfaces were varied. The identified equations achieved an accuracy comparable to existing, more complex models, yet are remarkably simple. The  best-performing equation was $F_f = F_0 \cdot d/w$, where $F_0$ is a constant dependent on the liquid and the surface. This equation can be used to calculate friction forces. However, it does not reveal the physical origin of energy dissipation in drops. Instead, it describes the consequences of energy dissipation: the elongation of the drop opposing surface tensional forces.

\end{abstract}

\section{Introduction} \label{sec:intro}
     \begin{figure}[h]
    \centering
    \includegraphics[width=0.5\linewidth,keepaspectratio]{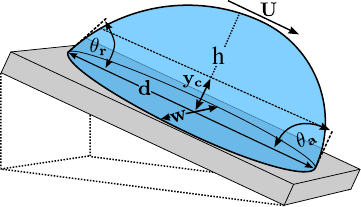}
    \caption{\sl Schematic of a drop on a tilted plate (adapted from~\cite{Li_2023}).   We use the symbols $d$ for the length, $w$ for the width, $\theta_{a}$ for the front contact angle, $\theta_{r}$ rear contact angle, $U$ for the velocity, $h$ for the height, and $y_c$ for the averaged geometric center point of the drop.
    }
    \label{fig:features_in_drop}
\end{figure}
      The behavior of sliding drops is essential in technical applications such as printing, coating, condensation in heat exchangers, and the dispersion of insecticides. However, it is still impossible to accurately predict how fast a drop slides along surfaces. The fundamental reason for this lack of knowledge is that the decisive processes occur on a length scale of less than 100 nm near the contact lines where solid, liquid, and vapor meet. It is not yet possible to monitor processes at such a small length scale with sufficient temporal resolution. Different equations have been proposed to describe the motion of drops. These equations are based on specific assumptions about energy dissipation processes \cite{bonn2009wetting,snoeijer2013moving}, such as viscous dissipation or contact line friction caused by defects, roughness, heterogeneity, or adaptation \cite{lepikko2024droplet,butt2018adaptive}. The traditional way of describing drop friction is through human insight and guided by fundamental physical laws.
      By contrast, this paper studies the ability of current artificial intelligence (AI) systems to perform this task.

      The subfield of AI concerned with finding an equation for a set of observations is known as either equation discovery (ED) \cite{Dzeroski1993} or symbolic regression (SR) \cite{Koza1994,Schmidt2009}. Nevertheless, challenges remain \cite{Kramer2026}: First, integrating discovered equations with current theoretical frameworks remains a largely unresolved challenge. Second, the search in the huge space of possible equations is aggravated by noisy data, which in turn complicates the choice of an equation of suitable complexity. We investigate both issues in the context of friction forces acting on drops sliding down a tilted plate.

\begin{figure*}[t]
    \centering
    \includegraphics[width=\textwidth]{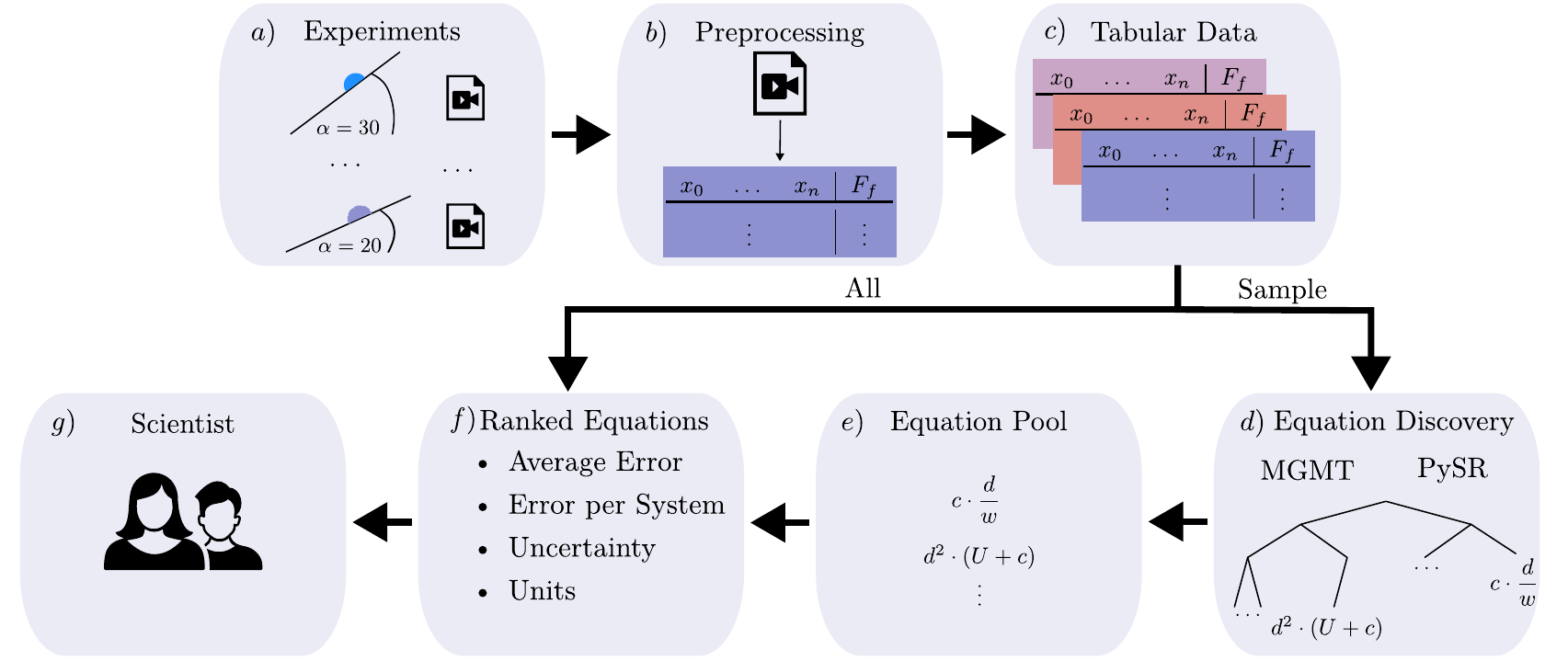}
    \caption{\sl Overview of our experimental setup. (a - c) The videos of recorded drops sliding down an inclined plate are converted into tables. (d and e) We use a subset of the tables for the equation discovery to propose potential well-fitting equations.
    (f and g) The best equations are tested on the complete data set and are interpreted.}
    \label{fig:overview_experimental_setup}
\end{figure*}

      We tested the ability of current symbolic regression in the field of drop friction \cite{Frenkel1948,Buzagh1956,kawasaki1960study,furmidge1962studies,TADMOR2008241,antonini2009general,mchale2022friction,humayun2022retention, PhysRevLett.130.058205,Shumaly2025,Butt25,Phenomenological_contact_line} as follows: First, drops that slide down an inclined plate were recorded with a high-speed video camera in side view  (\Cref{fig:features_in_drop,fig:overview_experimental_setup}a). From videos, we extracted the position and shape of drops and list values in a table using image recognition (\cref{fig:overview_experimental_setup}b). Measurements with different tilt angles, different surfaces, and different liquids were performed, resulting in several data sets (\cref{fig:overview_experimental_setup}c). On a sampled subset of this data we apply equation discovery. Afterwards, the most promising equations were tested on all data (\cref{fig:overview_experimental_setup}d and e). For each liquid-surface combination, separate constants were allowed, the correctness of its units was checked, and its uncertainty was calculated (\cref{fig:overview_experimental_setup}f). For the equations that performed the best on average and per system, we provide an interpretation of the found equations and compare them to previously proposed equations (\cref{fig:overview_experimental_setup}g). This approach is one of the first examples of a empirical study of applying equation discovery to a yet unsolved physical real-world problem.

      We continue by discussing the fundamental physics of drop friction experiments and introducing equation discovery.

    \subsection{Physics of Drop Friction}
        When a liquid drop is placed on a tilted plate (\cref{fig:features_in_drop}), it will slide down provided that the drop is large enough and the tilt angle $\alpha$ is high enough. Hereby
        \begin{align}
            F_g = m  g  \sin \alpha \
            \label{eq:gravitationForce}
        \end{align}
        describes the gravitational force acting on the drop, $m$ is the mass of the drop and $g$ is the acceleration due to Earth's gravity. The friction forces $F_f$ acting on drops sliding down can be determined by monitoring their position and velocity versus time \cite{Li_2023,yilbas2017dynamics,olin2013water}. The equation of motion is therefore:
        \begin{align}
            F_f = m  g  \sin \alpha \ - m^\ast \frac{\text{d}U}{\text{d}t}
        \end{align}
        where $m^\ast$ is the effective mass of the drop, which takes into account rolling motion. In general, the friction force depends on the velocity of the drop, $U$. After a long way of sliding, drops reach a constant steady state velocity and the friction force is equal to $F_g$.

        Three equations were proposed for setups similar to ours and will be used as a basis for comparison throughout this work. The first equation to describe drop friction is the so-called Furmidge equation: \cite{kawasaki1960study,furmidge1962studies}
        \begin{align}
            \label{equ:Furmidge}
            F_f = w\gamma k\left(\cos\theta_{r} -\cos\theta_{a}\right)
        \end{align}

        This equation is obtained by integrating the horizontal capillary force per unit length in the direction of tilt along the contact line. The Furmidge equation is not only valid for stationary drops, but also valid for moving drops. Then velocity-dependent parameters $w$, $k$ , $\theta_{r} $, and $\theta_{a} $ have to be used, where $w$ is the width of the drop, $\gamma$ is the surface tension of the liquid, $\theta_{r}$, $\theta_{a}$ are the rear and front contact angles of sliding drops and $k$ is a prefactor that depends on the shape of the drop's contact line. For a  hypothetical, cylindrical drop, $k = 1$. For other shapes, $k$ is slightly lower \cite{extrand1995liquid,antonini2009general,humayun2022retention}. The Furmidge equation ignores viscous dissipation in the bulk and capillary forces completely dominate.

       Alternatively, McHale et al., defined a coefficient of drop friction $\mu$ by the ratio
        \begin{align}
            \label{equ:McHale}
            \mu = \frac{F_f}{F_n}.
        \end{align}
        Here, $F_n$ corresponds to the normal force (adhesion force) \cite{ljbc-k193,mchale2022friction}. This ratio was taken in analogy to the solid-solid friction described by Guillaume Amontons. Based on this definition, $F_f$ can be written by
        \begin{align}
            \label{equ:McHaleFriction}
            F_f = \mu F_n = kw \gamma \Delta \theta  \; \sin \theta_{avg}
        \end{align}
         where $\theta_{avg} = (\theta_{a} + \theta_{r})/2$ and the contact angle hysteresis is $\Delta \theta = \theta_{a} - \theta_{r} $\cite{ljbc-k193}.

        The third equation was derived empirically by Li et al. \cite{Li_2023} by defining a friction coefficient $\beta$ which is specific for a liquid-surface combination
        \begin{align}
            \label{equ:xiaomei}
            F_f = F_0 + \beta w U \eta \ \ ,
        \end{align}

        where $U$ the velocity of the drop, and $\eta$ the viscosity of the liquid. \Cref{equ:xiaomei} includes a threshold force $F_0$ because drops can rest on surfaces ($U = 0$) even when subject to an external gravitation force. This equation uses $\beta$ as a constant for specific liquid-surface combinations.

        Equations \cref{equ:Furmidge}, \cref{equ:McHaleFriction}, and \cref{equ:xiaomei} are based on different mathematics and parameters to describe friction forces. Here we question: Can equation discovery open new perspectives and, thereby, help find new, even better, or simpler equations to characterize drop friction?

    \begin{figure*}[t]
        \centering
        \includegraphics[width=\textwidth]{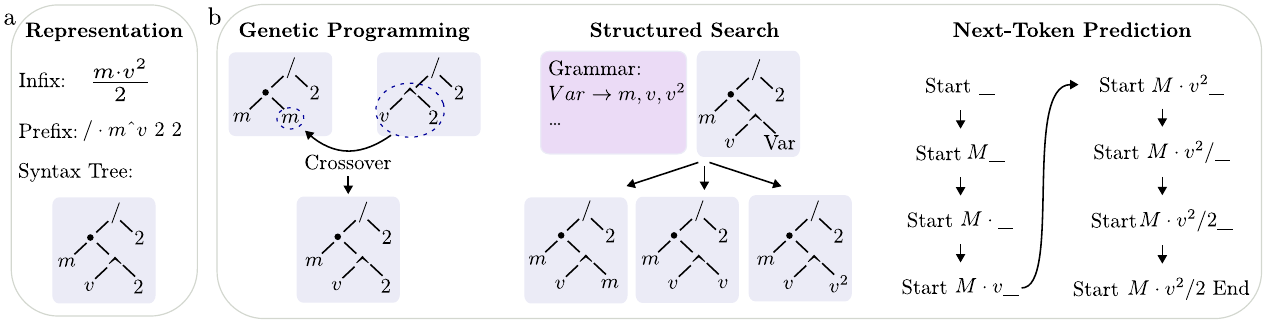}
        \caption{\sl Equation discovery is the simultaneous search for the equation structure and parameters that fit a data set.
        a) Equations can be represented in different ways. b) Most equation discovery systems can be grouped into three categories: 1. Genetic Programming \cite{DBLP:conf/gecco/BurlacuKK20,DBLP:journals/corr/abs-2305-01582,mundhenk2021seeding}: New equations are generated through random mutation and crossover in an equation population. 2. Structured Search \cite{brence2023dimensionally,brugger2025neural}: The search space is structured, e.g., by a grammar, and then exhaustively searched. 3. Next-Token Prediction \cite{petersen2021deep,biggio2021neural,DBLP:conf/iclr/ShojaeeMGFR25}: A previously trained neural network generates equations as strings; these equations can be further improved through feedback loops.}
        \label{fig:example_equation_discovery}
    \end{figure*}

    \subsection{Equation Discovery}

     Equation discovery originated in the 1970s, when Pat Langley and Herbert Simon began modeling the process of scientific discovery on computers. They started with the search for known equations from physics, given historical or synthetic data. Initially, the interest was in the historical reconstruction and in the understanding of the cognitive processes that could lead to some of the equations. The process has led to the development of the first equation discovery system,  BACON \cite{Langley1977,Langley1987}.

     For given data sets of measurement values, we seek algebraic functions $f(\mathbf{x}, \mathbf{c}) = y$ that map the independent variables $\mathbf{x}$ and the constants $\mathbf{c}$ to the dependent variable $y$. In contrast to standard regression methods, which fit parameters to a predefined model \cite{DBLP:journals/air/MakkeC24}, equation discovery searches over the space of mathematical expressions, including different operators (e.g., +, /, sin \dots), to identify both the structure and parameters of equations that describes the data set of measurement values.

    Algebraic expressions can be represented in three different ways, which we illustrate by the exemplary term $m \cdot v^2/2$.    This representation is called infix notation and the operators are placed between operands. In the prefix notation, the operators ($\cdot$~, $ / $~ and ~$\hat{}$~) are placed before the operands ($/\cdot   m\ \hat{\ }\ v\  2\ 2$).  The prefix notion can be directly transformed into a syntax tree (\cref{fig:example_equation_discovery} a), where the inner nodes represent operators, and the leaf nodes represent constants or variables. Most equation discovery systems use the prefix or syntax tree representation internally, as these representations do not need brackets to denote which operator is evaluated first.
     In the following, we introduce three methods for gathering equation candidates.
     Genetic programming \cite{mundhenk2021seeding,DBLP:conf/gecco/BurlacuKK20,DBLP:journals/corr/abs-2305-01582} concepts start with a population of syntax trees (\cref{fig:example_equation_discovery} b). New equations are generated using mutations and crossovers. Mutations mean replacing an operator with another one, and crossovers mean replacing a subtree in one equation with a subtree of another equation. The better the syntax tree fits the data, the higher its chance is to be sampled into the population for the next round. As this process can be parallelized, many equations are tested in an unstructured way. There is no guarantee that the best equation is found \cite{overview_of_genetic_algorithms}. In contrast to this, structured searches \cite{brence2023dimensionally,brugger2025neural} use a grammar or enumeration to search for a good equation. A structured search will converge to an exhaustive search given enough search time and will find the best equation in the search space. Finally, next-token prediction approaches include a pretrained neural net (NN). This network is trained based on millions of equations and data set pairs and predicts the equation as text from left to right. Next-token prediction approaches are quite fast, as they do not need a search. However, their performance collapses as soon as they are applied outside of their training data.
     Therefore, we use a genetic programming approach for the initial search for equations, and the resulting equations are used to define a grammar and perform a structured search.

       In our case study, we investigate how equation discovery concepts can be applied to describe friction forces of drops. What characteristics must equation-finding systems have in order to find physically correct equations? Can these equations be meaningfully interpreted? How well do the equations describe the measurements?

\section{Results}
\label{sec:results}
We ran two equation discovery frameworks,  PySR \cite{DBLP:journals/corr/abs-2305-01582} and MGMT \cite{brugger2025neural}. Each was run multiple times, on 500 randomly sampled measurements, with MGMT using up to 250\,000 simulation steps, and we always save the best 500 equations for further analysis\footnote{The code used for this paper is available at: \url{https://github.com/wwjbrugger/EquationDiscoveryDropFriction}}. Over all PySR and MGMT runs we collected 2180 equations. By considering only equations with a maximum of one constant and using Sympy \cite{10.7717/peerj-cs.103} to bring the equations into a canonical form, we reduced our set of candidate equations down to 596 equations. After filtering out 228 equations that did not fulfill the unit constraint and 25 equations that resulted in a runtime error, we are left with 343 equations. In the following, we report the errors for the most promising equations across all data sets and interpret the equations with the lowest mean absolute error in comparison to the current state of the research.

\subsection{Mean Error over all Data Sets}
\label{sec:results:mean_all_data_set}
In total, we have 70 data sets for 8 liquid-surface combinations on various tilt angles.
 A summary of the tested liquid-surface combinations are provided in \cref{tab:material_properties}.

        \begin{table}[ht]
        \caption{\sl Properties of tested liquid-surface combinations: $\eta$ viscosity (in $10^{-3} Pa \cdot s$), $\beta$ friction coefficient, $\theta_{as}$ static advancing and $\theta_{rs}$ static receding contact angles. PFOTS-Si-water stands for perfluorodecyltrichlorosilane (PFOTS) coating on silicon wafers (details of sample preparation are provided in \cite{Li_2023}. Details of the preparation of the silicone nanofilaments (SNF) surfaces are provided in \cref{sec:appendix_superhydrophobic} in the Supporting Information.}
        \label{tab:material_properties}
           \centering
           \begin{tabularx}{\linewidth}{lrRRR}
               \toprule
                \textbf{Liquid-Surface} & $\eta\phantom{00}$ & \textbf{$\beta\phantom{00}$} & \textbf{$\theta_{a}\phantom{^*}$} & \textbf{$\theta_{r}$$\phantom{^*}$} \\
                &  \footnotesize[$10^{-3} Pa \cdot s $] \\
                \midrule
                 Water-PFOTS-Si & 0.92 & 96\phantom{.00} & 116$\phantom{^*}$ & 86$\phantom{^*}$ \\
                  20\%-Glycerol-Teflon-Au & 1.7\phantom{0} & 59\phantom{.00} & 115$\phantom{^*}$ & 104$\phantom{^*}$ \\
                   30\%-Glycerol-Teflon-Au & 2.5\phantom{0} & 56\phantom{.00} & 112$\phantom{^*}$ & 102$\phantom{^*}$ \\
                 40\%-Glycerol-Teflon-Au & 3.8\phantom{0} & 41\phantom{.00} & 111$\phantom{^*}$ & 101$\phantom{^*}$ \\

                 Water-Fthiols-Au & 0.92 & 56\phantom{.00}& 120$\phantom{^*}$ & 92$\phantom{^*}$ \\
                \midrule
                 50\%-Glycerol-SNF &  5.97 & 11.6\phantom{0}  & $148^*$ & $148^*$ \\
                 70\%-Glycerol-SNF & 17.8\phantom{0} & 0.51 & $147^*$ & $146^*$ \\
                 90\%-Glycerol-SNF &  142.4\phantom{0} & 0.03 & $148^*$ & $146^*$ \\
                \bottomrule
            \end{tabularx}
            \\\ \\
            *Measuring the contact angles, $\theta_a$ and $\theta_r$ on SNF surfaces is challenging. Although the theoretical angle is 180$^{\circ}$, due to limitations of practical optical instruments, we can only measure the contact angles to values close to 140$^{\circ}$.

        \end{table}

\renewcommand{\arraystretch}{1.5}
\begin{table*}[!htbp]
\caption{\sl \textit{MAE} and \textit{$R^2$} of the best equations found during the equation discovery with only one free constant $c$. For comparison, we also add the previous suggested equations: \cref{equ:xiaomei} rank \textit{MAE} 3  \cite{Li_2023},  \cref{equ:McHaleFriction} rank \textit{MAE} 75 \cite{ljbc-k193}, and \cref{equ:Furmidge} rank \textit{MAE} 76 \cite{tadmor2021open,furmidge1962studies,kawasaki1960study}. \Cref{equ:xiaomei}  uses two constants.  An extended version of this table is given in the Supporting Information \cref{tab:results_acc_cross_validation_long}. For better readability, we formatted the equations and manually removed duplicates missed by the automated removal with SymPy.
Note that some equations are mathematically distinct but equivalent under constant fitting (e.g., $c \cdot w =  \frac{w}{c'} $). We use ``$\dots \dots$'' if we skipped equations.
    }
 \label{tab:results_acc_cross_validation}
    \centering
\begin{tabularx}{0.8\linewidth}{lRRR|RRR}
\toprule
& \multicolumn{3}{c}{\textit{MAE} [$N$]} & \multicolumn{3}{c}{$R^2$} \\
Equation  & Fold mean test  &  Train all  &  Rank $\downarrow$  &    Fold mean test   &  Train all   &  Rank  \\
  &   $10^{-6}$  &   $10^{-6}$  &    &    &    &   \\
\midrule
 $ \displaystyle c \cdot \frac{d}{w}                     $ &  9.3  &  9\phantom{.0}  &  1  &  0.29  &  0.4\phantom{0}  &  1  \\
 $ \displaystyle c \cdot \frac{d}{ \theta_{r}  y_c} $ &  9.5  &  9.2  &  2  &  0.16  &  0.27  &  4  \\
 $ \displaystyle c + \beta  w  \eta  U                  $ &  9.6  &  9.3  &  3  &  -1.44  &  -1.05  &  97  \\
 $ \displaystyle c \cdot \frac{ d}{\theta_{r}}                $ &  10.1  &  9.8  &  4  &  0.09  &  0.24  &  7 \\
$ c \cdot  d^{2} $                                        &  10.1  &  9.8  &  5  &  -0.36  &  0\phantom{.00}  &  27  \\
$\dots \dots$ \\
$ \displaystyle c \cdot \frac{ y_c}{\theta_{m}^{2}} $     &  13.6  &  12.7  &  40  &  0.16  &  0.27  &  3  \\
$ \displaystyle c \cdot \frac{1}{w} $                              &  13.7  &  12.9  &  41  &  0.24  &  0.33  &  2  \\
$\dots \dots$ \\
$ c \cdot w \left(\theta_{a} - \theta_{r}\right) \cdot \sin{\left(\displaystyle\frac{\theta_{a}}{2} + \displaystyle\frac{\theta_{r}}{2} \right)} $                                                &  14.7  &  14.2  &  75  &  -26.96  &  -26.49  &  135 \\
 $c \cdot w  (\cos \theta_{r} - \cos \theta_{a})$  &  14.8  &  14.3  &  76  &  -26.94  &  -26.47  &  133  \\
$\dots \dots$ \\
$ c $                                                     &  20.1  &  18.9  &  118  &  -0.13  &  0\phantom{.00}  &  28  \\
\bottomrule
\end{tabularx}

\end{table*}
The data sets, and the equation output of the best found equations are plotted in the Supporting Information (\cref{Fig:prediction_equations_and_dataset}). For the analysis, we split the data sets into three subsets for a 3-fold cross-validation. We ensure that each fold includes at least one data set from each liquid-surface combination. In each cross-validation, $\nicefrac{2}{3}$ of the experiments are used as training data to fit the constants. The other $\nicefrac{1}{3}$ of the data is the test set, for which we calculate a fold mean test error (second and fifth column in \cref{tab:results_acc_cross_validation}). To ensure that data sets with many data points do not have more influence than small data sets, we calculate errors for each data set and then average them across all data sets $\mathbf{D}$.

\begin{equation}
  \textit{MAE} (\mathbf{D}, f)= \frac{1}{|\mathbf{D}|}\sum_{j=0}^{|\mathbf{D}|} \frac{1}{|\mathbf{D}_j|} \sum_{i = 0}^{|\mathbf{D}_j|} (\mathit{abs}(f(\mathbf{x}_{ji}) - \mathbf{y}_{ji}))\\
\label{eq_MAE}
\end{equation}
The coefficient of determination $R^2$
:
\begin{equation}
  R^2 (\mathbf{D}, f)= \frac{1}{|\mathbf{D}|}\sum_{j=0}^{|\mathbf{D}|} 1-\frac{\sum_{i = 0}^{|\mathbf{D}_j|}(f(\mathbf{x}_{ji})- \mathbf{y}_{ji})^2 }{\sum_{i = 0}^{|\mathbf{D}_j|}( \mathbf{y}_{ji} - \bar{\mathbf{y}}_m)^2}  \\
     \\
\label{eq_R2}
\end{equation}

In \cref{eq_MAE,eq_R2}, we use the $|\cdot|$ notion to indicate the number of elements in a set, $f(\mathbf{x})$ is the result of the found equation, $\mathbf{y}$ is the measured friction force and $\bar{\mathbf{y}}_m$ is the average friction force for liquid surface combination $m$.

An \textit{MAE} (\cref{eq_MAE}) of 0  indicates an exact fit. The higher the \textit{MAE}, the worse an equation fits. The range of \textit{MAE} values is expected to range at a magnitude smaller than the measured friction force, which is roughly $5 \cdot 10^{-5} N$. A coefficient of determination $ R^2=1$  (\cref{eq_R2}) indicates a perfect match of the equation to the measured values. If the equation calculates the average $\bar{\mathbf{y}}_m$ for each liquid surface combination, then $R^2=0$. The $R^2$ can even become negative when the equation calculates data that are less accurate than the average $\bar{\mathbf{y}}_m$ for each liquid surface combination.

In the next step, all data sets are combined, and the constants for each equation are calculated by fitting the equations to all data. The \textit{MAE} for the combined data sets is given in the third and sixth columns of \cref{tab:results_acc_cross_validation}. Finally, we  rank the equations by $\textit{MAE}$ (fourth column) and $R^2$ (seventh column), respectively.
For comparison,  we add the already suggested equations \cref{equ:xiaomei} (rank according to \textit{MAE} = 3), \cref{equ:McHale} (rank \textit{MAE} = 75), and \cref{equ:Furmidge} (rank \textit{MAE} = 76) to the table.
The \cref{equ:xiaomei} contains two constants ($\beta $ and $ c_0$), in contrast to our limitation to the equation discovery system, which only allows one constant.

In the following section, we will discuss the equations listed in \cref{tab:results_acc_cross_validation}. In the Supporting Information \cref{tab:results_acc_cross_validation_long}, we give an extended version of the table together with the calculated uncertainties.

\section{Discussion}
\label{sec:discussion}

\subsection{Interpretation of the Equations}
\label{sec:results:interpretation_equations}

The seven best equations found by equation discovery (ranked 1, 2, 4, 5, 6, 7, 8) contain the parameter $d$, which is the length of the sliding drop. This finding contrasts with equations reported in the literature, in which this parameter is not discussed. The \cref{equ:xiaomei} is manually added and appears at rank 3 with respect to \textit{MAE}. The \textit{MAE} for the first five equations differs only by $0.8 \cdot 10^{-6}$~N, which is $<10$ \% of the reported friction force at the onset of sliding \cite{Li_2023}.

The equation with the lowest mean absolute error is $ \displaystyle c \cdot \nicefrac{d}{w}$ (\cref{tab:results_acc_cross_validation}). The ratio of length-to-width, which we call the aspect ratio in the following, is proportional to drop friction. Length and width of the drop are not independent parameters, but at a given drop volume, only the aspect ratio is important. Sessile drops have a circular contact area and thus $w = d$. The static friction force just before the drop starts to slide down the substrate corresponds to $c_0$, which is $F_0$ in the Furmidge equation. With increasing velocity, the drop becomes longer, and the width (and height) decreases as the volume of the drop remains constant. Our equation discovery indicates that the aspect ratio of a sliding drop is a very good description of the friction force acting on the drop. However, it does not tell us anything about the physics (causality) of friction.

The second best equation, $ \displaystyle c \cdot \nicefrac{d}{ \theta_{r} y_c}$, includes the rear contact angle. This equation also includes changes in the height of the averaged geometric center point  $y_c$, which decreases similarly to the width with the velocity of the drop. The dynamic rear contact angle monotonically decreases with increasing velocity, too. Thus, the term $y_c \theta_{r}$ consists of two monotonically decreasing parameters with velocity. In addition to the shape of the drop, this equation indicates that the rear side of the drop is important. The rear contact angle reflects dissipation processes that contribute to the drop friction. The front contact angle appears first in an equation ranked 7 (\cref{tab:results_acc_cross_validation_long}), which suggests that dissipation at the rear contact line is higher than at the front contact line.

The equation ranked at place 3 with a slightly higher mean error corresponds to the equation postulated by Li et al. \cite{Li_2023}. At zero drop velocity, a constant static friction force acts on the drop. This is the force just before the drop starts to slide. The friction force is then proportional to the velocity and the width of the drop. This equation is the first where $F \propto w$, and it shows that energy dissipation increases with velocity.

The equation ranked at place 4 is similar to the equation ranked 2, but does not contain the height of the averaged geometric center point $y_c$ as a parameter. With equation $c \cdot d^2$ ranked at position 5, the expression simplifies, and only the length dependence is considered with a quadratic term. A correlation to the width or rear contact angle is not required here. Overall, the \textit{MAE} for those equations differs only marginally.

Furmidge equation (\cref{equ:Furmidge}) is ranked at place 76. In terms of geometry, the Furmidge equation includes height changes of drops via the contact angles. In addition, width changes play a role. However, the Furmidge equation represents the physics of friction. Friction forces of sliding drops are related to energy dissipation in the drop. Energy dissipates inside the drop by molecular interactions, at interfaces to air, and at the solid interface. Bodziony et al. \cite{bodziony2024contribution} simulated that the major contribution to the dissipation of sliding drops happens close to the three-phase contact line. Thus, the length and the shape of the three-phase contact line are important. In the Furmidge equation, the shape of the three-phase contact line affects the k-factor and the drop width \cite{doi:10.1021/acs.langmuir.5c01302}. In the Furmidge type equation ranked at place 76, the parameter $c$ is constant for a given solid-liquid combination and all drop velocity. Thus, velocity dependent changes of the shape of the three-phase contact line $c(v) = k(v)$ are excluded in our search, and thus the error of the Furmidge equation increases.

In order to better judge the results, we also described friction forces with only a constant $c$ for each liquid-surface combination. This approach results in a \textit{MAE} of around $20 \cdot 10^{-6}$~N and ranks 118$^{th}$. The \textit{MAE} represents the average distance between measured and calculated friction force values. The $R^2$ score indicates the proportion of variance in the measured friction forces that is explained by the values calculated from the equations. As the experimental data is noisy -- in particular in the measured front and rear contact angles -- we expect a different ranking of equations. Indeed, the picture changes, but only behind rank 1. Two equations $  \displaystyle c \cdot \nicefrac{1}{w}$ and $  \displaystyle c \cdot \nicefrac{ y_c}{\theta_{m}^{2}}$  appear in the $R^2$  ranking at position 2 and 3. Both equations reflect the geometric changes of drops.

 Why do changes in the geometry of the sliding drop appear so frequently in found equations and why do they play a role in friction? The proportionality between drop stretching $\displaystyle \nicefrac{d}{w}$ and friction force indicates that energy dissipation causes drop elongation. Most dissipation occurs at the three-phase contact line. To elongate the drops, the friction at the receding must be higher than that at the advancing contact line. The elongation of a drop increases its surface area by $\Delta S$, which requires energy $\Delta E = \gamma \Delta S$. What is the magnitude of the force required to stretch a hemispherical drop into a hemi-ellipsoidal shape? In a rough estimate, we considered the surface area change of a prolate half-ellipsoid with half-axes $h = w/2$ (\Cref{fig:features_in_drop}). The capillary force is $ \displaystyle F = \gamma \cdot \nicefrac{\text{d}S}{\text{d}d}$ at constant volume. For calculating the force, we took a PFOTS-Si surface where the water contact angles are closest to 90$^\circ$ among experiments. For a 30 $\mu$L water drop stretched from $d/2 = w/2 = h/2 = 4.85$ mm to $d/2 = 5.5$ mm the force corresponds to $\approx 43\ \mu$N. For this experiment, the friction forces measured on PFOTS surfaces are $\approx 218\ \mu$N (Supporting Information \ref{app:Surfa}).

\subsection{Error per System}
\label{sec:results:error_per_system_No}

Noteworthy \cref{equ:xiaomei} is ranked at place 97 with a negative $R^2$ score. Thus \cref{equ:xiaomei} is even less predictive than a pure constant according to the $R^2$ score. To analyze the reason for this discrepancy  (\cref{tab:results_acc_cross_validation}), we calculate our metrics across all data sets, including different surfaces and liquids.

\begin{figure*}[t]
\begin{center}
\includegraphics[width=\linewidth]{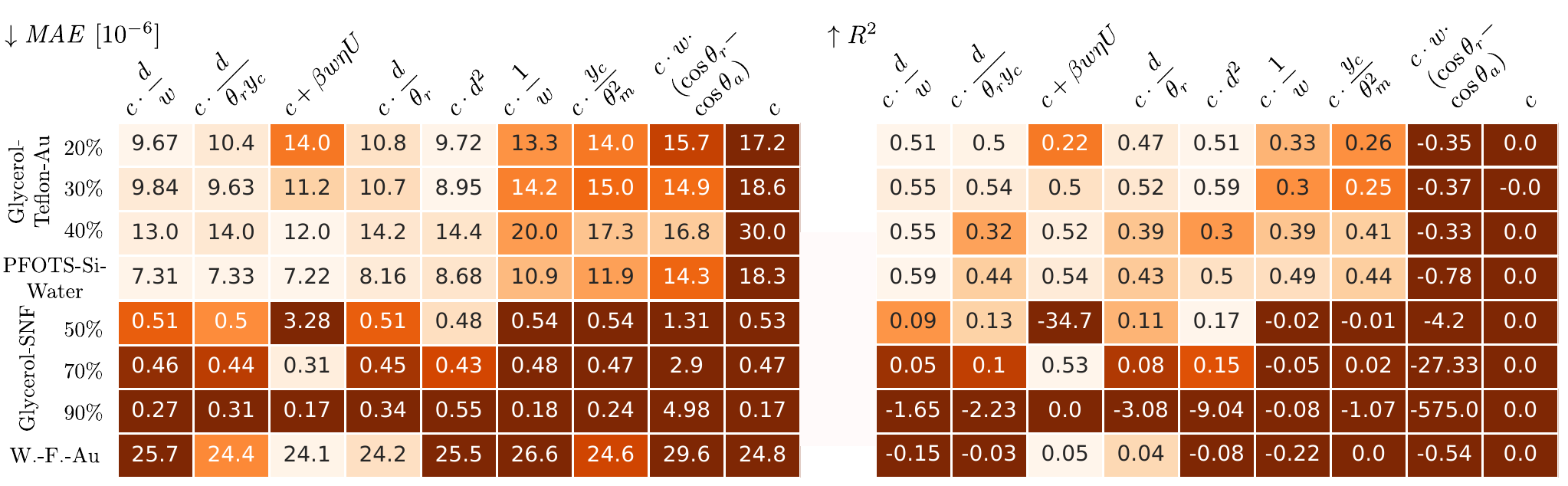}
\caption{\sl \textit{MAE} (left side, lower values are better) and $R^2$ (right side, values closer to 1 are better) of the best equations for each surface-liquid combination. The color coding in the tables is row-wise. Brighter means better, and if the performance of an equation is equal to or worse than the performance of just a constant, the cell is highlighted in dark red. For the first four liquid-surface combinations, the best equations perform better than a constant. For the bottom four liquid-surface combinations, neither the equations found by the equations discovery system nor the previously suggested equations (columns 3, 7, 8) perform much better than just a constant. W.-F.-Au stands for Water-Fthiols-Au.}
\label{fig:error_per_system_heatmap_MAE}
\end{center}
\end{figure*}

Here, we calculate the \textit{MAE} (left) and $R^2$ (right) for each equation listed in \cref{tab:results_acc_cross_validation} and for each individual surface-liquid combination (\cref{fig:error_per_system_heatmap_MAE}). First, we notice that the \textit{MAE} for Glycerol-SNF combinations are the smallest. Already, a simple constant can be used to estimate the measured friction force. For Glycerol-SNF combinations, most equations with more parameters perform worse or are only slightly better, which is also confirmed by $R^2$ values, which only sometimes become slightly larger than 0. The reason for including superhydrophobic surfaces was to include low-friction surfaces as an extreme case. But very small friction forces for these surfaces provide no variation of the drop parameters, $d$, $w$, $\theta_r$, etc, and they do not vary much with different tilt angles. Thus, those surfaces are not helpful for finding meaningful new equations.

For glycerol drops on Teflon surfaces (Teflon-Au) and water drops on PFOTS-Si, the discovered equations perform better than a simple constant. In these cases, the $R^2$ is positive, centered mostly around 0.5. Here $ \displaystyle c \cdot\nicefrac{d}{w}$, which was ranked at the first position according to \textit{MAE}, performs best ($R^2 > 0.5$). Furmidge equation \cref{equ:Furmidge} is only slightly better in \textit{MAE} than a constant and even worse than a constant considering $R^2$.

For all discovered equations, water drops on Fthiols-Au is the system with the highest \textit{MAE}. Basically, no equation is able to achieve significantly better results than fitting just a constant. In particular, the measured friction forces for Fthiols-Au samples have a high variance (\Cref{Fig:prediction_equations_and_dataset}).
This variance suggests that the experimental results are prone to a systematic error and not just an error due to measurements of the input variables. This systematic error could be due to the wear of the thiol-coating on Au with an increasing number of drops sliding along the surface.

\section{Conclusion} \label{sec:conclusion}
Equation Discovery is a tool that provides new perspectives on the friction forces of sliding drops. The best equation found, $ \displaystyle c \cdot\nicefrac{d}{w}$, describes the friction force in terms of changes to the geometry of the contact area between the drop and the solid surface. With this equation, friction forces can be calculated, but it does not reveal the source or the physics of friction. Friction forces of sliding drop arise from contact angle hysteresis, viscous dissipation inside the liquid, at the solid interface, and, in particular, close to the three-phase contact line.

Why did the Furmidge equation, which is based on the underlying physics, not come out as the best description of drop friction? First, it does not take into account bulk viscous dissipation. Second, the measurement of contact angles is prone to higher errors compared to length and width measurements.

 An extended data set with multiple nominally identical experiments for each tilt angle would reduce noise due to pinning of the contact line at imperfections of the sample surface. We also note that the starting condition for the tilted plate experiment depends on the tilt angle. The higher the tilt angle, the higher is the distance that drops falls down on the surface. Possibly this variation leads to different $ \displaystyle \nicefrac{F_f}{w}$ values in dependence of  $U  \eta$ \cite{Li_2023}.

Reproducibility and the ability to conduct more experiments are the two main arguments for automating the tilted plate setup. We are optimistic that more and increasingly precise data will verify Furmidge's equation  and may also lead to new insights into the dissipation mechanisms of sliding drops on smooth and rough surfaces.

\section{Experimental, Methods and Procedures}
\label{sec:method}
\begin{figure*}[t!]
    \centering
    \includegraphics[width=0.6\linewidth,keepaspectratio]{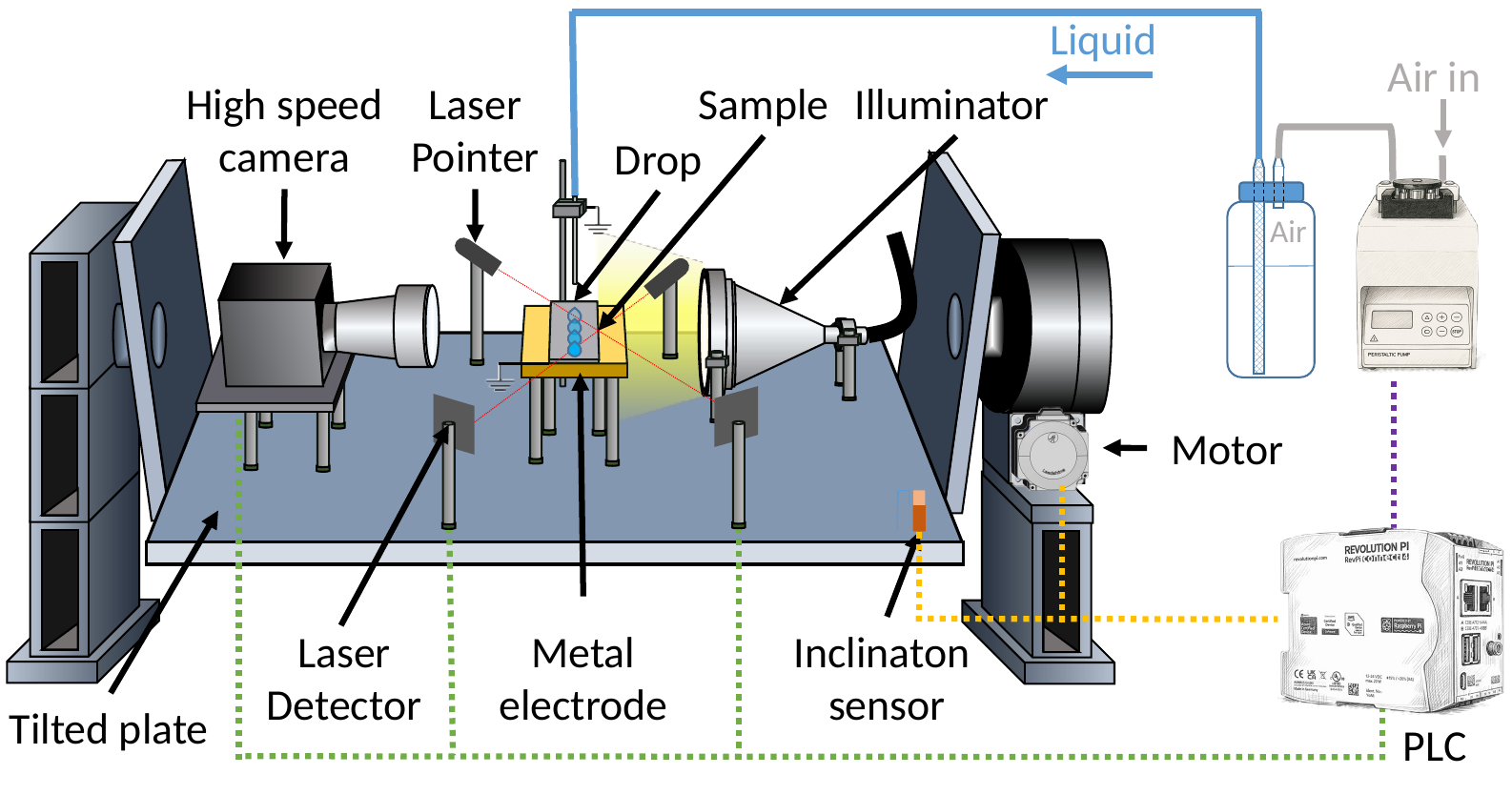}
    \caption{\sl The automated tilted plate setup. With the rotating table, the inclination angle $\alpha$ is set. A peristaltic pump dispenses a drop of liquid onto the sample surface. When the drop passes through the first laser barrier, the recording begins and ends when the drop reaches the second laser barrier.  }
    \label{fig:autom_setup}
\end{figure*}
     \subsection{Data Gathering} \label{sec:method:data_gathering}
        We measure the sliding behavior of liquid drops using a tilted-plate arrangement, which was described in detail previously \cite{Li_2023, shumaly2023deep}. To enable fully automatic operation, we implemented several new components, including a stepper motor (Leadshine CS-M23480 with CS-D808 driver), an inclination sensor (DIS QG65-KI-360H-AI-CM), two laser detectors, and a Kunbus REVPI Connect 4 programmable logic controller (PLC).

        The PLC controls the tilt angle $\alpha$ in a closed loop using feedback from the inclination sensor and the stepper motor (\Cref{fig:autom_setup}). Once the rotating table reaches the target angle, the PLC triggers the peristaltic pump (MINIPULS 3, Gilson) to dispense fluid. We used distilled water (conductivity $1\;\mu\text{S}/\text{cm}^{-1}$; Gibco, Thermo Fisher Scientific) and water-glycerol mixtures. The peristaltic pump dispenses $32~\mu\text{l}$ drops through a grounded blunt-ended syringe needle (outer diameter 1.5 mm). Drops detach from a height of approximately 5 mm above the surface. When drops slide down the inclined plane, they pass two optical light barriers. The peristaltic pump continues until either the light barriers or the camera detects a deposited drop. Then the pump is stopped. Next, the PLC waits for the high-speed camera to record and save the video before initiating the next cycle. This sequence, i.e. pump activation, drop formation, and video acquisition, is repeated automatically. Further details of the system architecture and control logic are provided in \cref{sec:appendix_architecture} in the Supporting Information.

        As an auxiliary fallback, drop detection and pump control can also be performed based on signals received from the camera. This functionality is implemented using YOLO \cite{jocher2023ultralyticsyolo,redmon2016lookonceunifiedrealtime} in combination with OpenCV \cite{opencv_library}, which also triggers the high-speed recording system. High-speed videos are acquired using a Photron FASTCAM Mini UX100 equipped with a TitanTL telecentric lens ($\times 0.268$, one inch, C-mount, Edmund Optics). Additional camera configuration details are provided in the Supporting Information \cref{sec:appendix_camera_setup}.

        With the automated setup, we expanded the data set reported previously \cite{Li_2023} by acquiring videos of drops sliding on superhydrophobic surfaces made by silicone nanofilaments (SNF, details in the Supporting Information \cref{sec:appendix_superhydrophobic}).
        This data set extended the range of probed wettability and results in a broader span of sliding velocities and ensures more comprehensive experimental coverage of friction force data.

\subsection{Processing of Videos}
 \label{sec:method:preprocessing}
To extract the parameters for the equation discovery from the videos (\cref{fig:features_in_drop}) the videos were analyzed using the 4S-SROF toolkit~\cite{shumaly2023deep,Shumaly2025}. First, the drop was isolated, and background features were removed. The drop position was detected, the region of interest was cropped, and the spatial resolution was enhanced using a super-resolution method. Now, we were able to extract the height of the center of mass of the drop $y_c$, length $d$, and velocity $U$. Next, an optimized polynomial fitting procedure was used to estimate the front $\theta_{a}$ and rear $\theta_{r}$ contact  angles. The method independently selects a set of points from the advancing and receding regions of the drop and fits a polynomial of optimal order to each.

In the used setup the drop width could not be directly measured. Therefore, we estimated the drop width for the entire data set using a machine learning-based approach~\cite{shumaly2024estimating}. Specifically, we employed a Long Short-Term Memory (LSTM) model, which receives as input the complete set of time series features calculated from the side view and estimates the drop width corresponding to the front view. A sliding window of size 20 was used. This approach lowered the root mean square error (RMSE) to \(67\,\mu\text{m}\), corresponding to an error of \(2.4\%\).

\subsection{Application of Equation Discovery}
 \label{sec:method:equation_discovery}

Once we preprocessed the videos of the drop sliding down the tilted plate into tables, we ran equation discovery to search for equations that describe the behaviour of the drops. We use a two-stage process. First, we explore the search space with the genetic programming framework PySR  as it allows to easily switch between assumptions about the structure of the search space. PySR logs the best equation across iterations and returns, at the end, a Pareto front that provides the best found equation for each complexity. The genetic search of PySR has the advantage that it can be parallelized very well; however, the search is not structured and can easily become stuck in local minima. For a structured search that converges to an exhaustive search with sufficient runtime, we use MGMT \cite{brugger2025neural}. MGMT is a neural-guided  Monte-Carlo tree search (MCTS) that uses a grammar to define the search space in which the equation is searched.

We use the grammar in \cref{tab:grammer} throughout our experiments. An example of how to apply the rules in the grammar to generate the equation $F_f = F_0 + \beta w U \eta $ \cite{Li_2023} is in the Supporting Information  in \cref{tab:example_grammar}. In the grammar, we use six variables ($d$, $w$, $\theta_{a}$, $\theta_{r}$, $U$, and $y_c$) to search for an equation that yields the friction force.
To improve the Monte-Carlo Tree Search in MGMT, we use the MCTS-extension AmEx \cite{derstroff2024amplifying}. AmEx ensures that each terminal node in the MCTS is visited only once so that, in each simulation, a new equation is tested. Additionally, the search in MGMT is controlled by a neural network

that can learn from previous searches and focus the search on the most promising regions from the start. To facilitate the learning of the guiding net, Hindsight Experience Replay \cite{vazaios2025adaptablehindsightexperiencereplay} is employed. With Hindsight Experience Replay, artificial samples based on the visited nodes during the search are added to the replay buffer to train the neural network.

\begin{table}[!htbp]
 \caption{\sl Grammar used with MGMT \cite{brugger2025neural} to structure the search space. The symbol $S$ denotes the start symbol and can be replaced according to the production rules in $R$. The remaining nonterminal symbols in $N$ can also be expanded. Once all nonterminal symbols have been replaced by terminal symbols, the construction of the equation is complete.}
    \label{tab:grammer}
 \centering
    \begin{minipage}{0.5\textwidth}
        \centering

\begin{align*}
\noalign{\textbf{Grammar}}\\
1.\!\!\!\!\!\!\!\!\!\!\!\!&&N     &=          &&\!\!\!\!\{\mathit{S}, \textit{Variable}, \mathit{I}\}\\
2.\!\!\!\!\!\!\!\!\!\!\!\!&&T     &=          &&\!\!\!\!\{+, -, \cdot, /, ^\wedge{}, \sin, \cos, \log, 2,  c, \mathit{d}\\
\!\!\!\!\!\!\!\!\!\!\!\!&&     &          &&\!\!\!\!\phantom{xx} \mathit{y_c}, \mathit{U}, \mathit{w}, \mathit{\theta_{a} }, \theta_{r}\} \\
3.\!\!\!\!\!\!\!\!\!\!\!\!&&R     &=          &&\!\!\!\!\{ \\
&& &\phantom{=}&& \!\!\!\!\!\!\!\!\mathit{S}\rightarrow{} + \, \mathit{S} \, \mathit{S}\\
&& &\phantom{=}&&\!\!\!\!\!\!\!\!\mathit{S}\rightarrow{} - \, \mathit{S} \, \mathit{S}\\
&& &\phantom{=}&&\!\!\!\!\!\!\!\!\mathit{S}\rightarrow{} \cdot \, \mathit{S} \, \mathit{S}\\
&& &\phantom{=}&&\!\!\!\!\!\!\!\!\mathit{S}\rightarrow{} / \, \mathit{S} \, \mathit{S}\\
    && &\phantom{=}&& \!\!\!\!\!\!\!\!\mathit{S}\rightarrow{} ^\wedge{}  \, \textit{Variable} \, 2\\
    && &\phantom{=}&&\!\!\!\!\!\!\!\!\mathit{S}\rightarrow{}  \textit{Variable} \\
    && &\phantom{=}&&\!\!\!\!\!\!\!\!\mathit{S}\rightarrow{}  \mathit{c} \\
    && &\phantom{=}&&\!\!\!\!\!\!\!\!\mathit{S}\rightarrow{}  \sin \, \mathit{I} \\
    && &\phantom{=}&&\!\!\!\!\!\!\!\!\mathit{S}\rightarrow{}  \cos \, \mathit{I} \\
    && &\phantom{=}&&\!\!\!\!\!\!\!\!\mathit{S}\rightarrow{}  \log \, \mathit{I} \\
    && &\phantom{=}&&\!\!\!\!\!\!\!\!\mathit{I}\rightarrow{}  \theta_{a}  \, |  \, \theta_{r} \\
    && &\phantom{=}&&\!\!\!\!\!\!\!\!\textit{Variable}\rightarrow{}  \mathit{d}  \, |  \, \mathit{y_c} \, |  \,  \mathit{U} \, | \mathit{w} \\
    && \phantom{A}     &\phantom{=}&&\!\!\!\!\}\\
4.\!\!\!\!\!\!\!\!\!\!\!\!&&S     &=          &&\!\!\!\!\!\mathit{Start}.
\end{align*}
\end{minipage}

\end{table}

\subsection{Constants and Units}

 \label{sec:method:constants}
Our data covers 8 different combinations of liquid and surface materials (\cref{tab:material_properties}).  Equations describing the forces acting on drops are expected to depend on material constants such as the viscosity of the liquid or the surface energy, i.e., the contact angle the liquid forms with surfaces.  Not all material constants that influence drop friction forces are known. Therefore, we allow liquid-surface specific constants, which are referred to as local constants in equation discovery.
These constants are optimized independently for each liquid-surface combination.
Also, the equations in the literature include local constants. The equations based on Furmidge  \cref{equ:Furmidge} and \cref{equ:McHale} introduce  a shape factor $k$. Li et al.  \cref{equ:xiaomei} have used constant $F_0$ and $\beta$, which have to be measured on the real system.
Using local constants has the disadvantage that material constants that do not vary in a system will not appear in the proposed equation, as they can be absorbed in the local constants, as shown in \cref{equ_local_variables}
\begin{equation}
    F_f = c_i \cdot \rho_i \dots = c'_i \dots  \qquad| c'_i = c_i \cdot \rho_i.  \label{equ_local_variables}
\end{equation}
 Adding constraints to the local constants such that $k$ should only be in the range 0 to 1 based on geometric approximation is left for future work.

\label{sec:method:units}
In physically plausible candidate equations, the units are consistent with the mathematical operations in the equation, e.g., for $+$ and $=$, the same units have to appear on both sides. One standard approach for handling units is to transform the task into a unit-free problem in a preprocessing step, as is done in AI-Feynman \cite{udrescu2020ai} using the pi-theorem. This approach, however, requires that the units of the constants are known before running the equation discovery system. As we cannot constrain the units of the constants from the beginning in our case, we have to take a different approach: We infer the unit of each node in the suggested syntax tree based on the unit propagation rules that can be defined for each mathematical operator. When a candidate equation has inconsistent units, we remove the equation from the equation pool. A detailed description of our approach is provided in \cref{sec:appendix:units} in the Supporting Information.

\subsection{Uncertainty Calculation}
\label{sec:method:uncertainty_calculation}
If two equations have the same performance, we prefer the equation with the smaller uncertainty.
To approximate the uncertainty $\Delta F_f$ for a given equation $f$, we use:
\begin{equation} \label{equ:error_propergation}
\Delta F_f = \sum_{i=0} \frac{\delta f(\mathbf{x})}{\delta x_i}  \cdot \Delta x_i
\end{equation}
The sum runs over all independent variables. $\Delta x_i$ denotes the measured uncertainty of a single feature and is given in \cref{tab:uncertainty}. To calculate the partial derivative $\nicefrac{\delta f(\mathbf{x})}{\delta x_i}$, we use the sympy package \cite{10.7717/peerj-cs.103}.  We calculate the mean uncertainty for each liquid-surface combination independently and report the average over all combinations for the found equations in the Supporting Information \cref{tab:results_acc_cross_validation_long}.

\begin{table}[!htbp]
\caption{\sl Uncertainty $\Delta$ of the features $x_i$ used in the equation discovery. The uncertainty of geometrical features is basically given by the pixel resolution of the video camera. The uncertainty in contact angles is determined by the fitting procedure and the magnitude of the contact angle \cite{shumaly2023deep}.}

\renewcommand{\arraystretch}{1.3}
\label{tab:uncertainty}
   \centering

   \begin{tabularx}{0.9\linewidth}{lLL}
   \toprule
    Symbol &Variable & $\Delta x_i$ \\
    \midrule
     $d$ & Length of drop &  $4.2 \cdot 10^{-5}$\,m\\
     $\theta_{a}$  & Front angle &  $ 3 $$^{\circ}$\\
     $\theta_{r}$  & Rear  angle & $3 $$^{\circ}$\\
     $\theta_{m}$  & Middle  angle & $3$$^{\circ}$\\
     $U$  &  Velocity of drop & $5 \cdot 10^{-3}\, \frac{m}{s}$\\
     $w$ &  Width of drop  &  $ 5 \cdot 10^{-5}$\,m\\
     $y_c$  & Height of center of mass of the drop &  $ 5 \cdot 10^{-5}$\,m\\
    \bottomrule
\end{tabularx}
\end{table}

\section*{Author contributions}
    Jannis Brugger -  Methodology, Software, Writing - Original draft preparation \\
    Yassin Riyazi  -  Data curation, Writing - Reviewing and Editing \\
    Sajjad Shumaly -  Data curation, Writing - Reviewing and Editing\\
    Rüdiger Berger -  Conceptualization, Writing - Original draft preparation \\
    Leonard Ries   -  Tilted plate setup Hard- and Software \\
    Xiaomei Li     -  Data curation\\
    Mira Mezini    -  Funding acquisition, supervision\\
    Hans-Jürgen Butt - Conceptualization, supervision, Writing - reviewing and editing\\
    Stefan Kramer    - Conceptualization, supervision, writing - reviewing and editing\\

\section*{Acknowledgments}
    This research project was partly funded by the Deutsche Forschungsgemeinschaft (DFG, German Research
Foundation) under Germany's Excellence Strategy (EXC-3057/1 „Reasonable Artificial
Intelligence“, Project No. 533677015).
    In addition, this project has received funding from (1) the Priority Program 2171 “Dynamic wetting of flexible, adaptive and switchable surfaces” (grant no. BE 3286/6-1: X.L., H.-J.B., R.B.); (2) the European Research Council (ERC) under the European Union’s Horizon 2020 research and innovation program (grant agreement no. 883631) (H.-J.B., S.S., Y.R. X.L.); (3) the German Research Society via the CRC 1194 (project ID 265191195) “Interaction between transport and wetting processes”, project and C07 (H.-J.B., R.B., Y.R. ). The authors thank Helma Burg, Azadeh Sharifi-Aghili, J\"urgen Thiel and Peter Stephan for the technical support and sharing their knowledge.

\section*{Financial disclosure}

None reported.

\section*{Conflict of interest}

The authors declare no potential conflict of interest.

\bibliographystyle{unsrtnat}
\bibliography{conference_definition_short,main}
\clearpage
\appendix
\section*{Supporting Information}
\addcontentsline{toc}{section}{Supporting Information}
\setcounter{figure}{0}
\setcounter{table}{0}
\setcounter{equation}{0}
\renewcommand{\thefigure}{S\arabic{figure}}
\renewcommand{\thetable}{S\arabic{table}}
\renewcommand{\theequation}{S\arabic{equation}}

\section{Example of Applying a Grammar}
    As an example, the rules listed in \cref{tab:grammer} are applied to derive equation $F_f = F_0 + \beta w U \eta $ \cref{equ:xiaomei} (\cref{tab:example_grammar}).

    \begin{table}[ht]
        \caption{\sl Example for applying the rules in \cref{tab:grammer} to generate \cref{equ:xiaomei}.}
        \label{tab:example_grammar}
        \centering

        \begin{tabularx}{\linewidth}{lL}
            \hline
            Equation & Rule from grammar \\
            \hline
            $F_f = S $ & $S \rightarrow + S S$\\
            $F_f = + S \ S $ & $S \rightarrow \cdot S S$\\
            $F_f = + S \ \cdot S S $ & $S \rightarrow \cdot S S$\\
            $F_f = + S \ \cdot S \cdot S \ S $ & $S \rightarrow c$\\
            $F_f = + c \ \cdot S \cdot S \ S $ & $S \rightarrow c$\\
            $F_f = + c \ \cdot c \cdot S \ S $ & $S \rightarrow Variable \rightarrow w$\\
            $F_f = + c \ \cdot c \cdot w \ S $ & $S \rightarrow Variable \rightarrow U$\\
            $F_f = + c \ \cdot c \cdot w \ U $ & Prefix to infix notion \\
            $F_f = c_0 + c_1 \cdot  w \cdot U \cdot  \eta$ & Replace constants \\
            $F_f = F_0 + \beta\ \cdot  w \cdot U \cdot  \eta$ & \\
            \hline
        \end{tabularx}
    \end{table}

\section{Architecture Overview Automated Setup} \label{sec:appendix_architecture}

    Two components power the automated video-recording system: the Controller (PLC) (Kunbus Revolution Pi 4 with AIO, MIO, DIO, DI, and two DO modules)  and the high-speed camera real-time software (HSC\_OPCUA). Their responsibilities are separated to ensure reliable, one-drop-at-a-time recording and to avoid conflicting commands.
    The Controller is responsible for reading the experiment list, setting the tilt angle, and controlling the pump according to a step profile whose duration depends on fluid viscosity and needle diameter. The controller also handles experiment sequencing and supervisory tasks (connection resets, preventing infinite loops, etc.).
    HSC\_OPCUA continuously receives frames from the high-speed camera and runs a detection algorithm. When a drop is detected, HSC\_OPCUA updates shared Boolean/state variables and triggers video recording. OPC UA is used for the communication and synchronization between the Controller and HSC\_OPCUA; it monitors saved recordings and coordinates the stepwise changes of tilt angle and pump activation while ensuring the camera records only one drop at a time.
    Further technical details about the drop-detection pipeline and recording logic appear in the sections below.

    \subsection{Camera Setup} \label{sec:appendix_camera_setup}
    \addcontentsline{toc}{subsection}{Camera Setup}
        The Photron FASTCAM Mini UX100 supports multiple operating modes:
        \begin{itemize}
            \item \textbf{Live view:} a continuous stream to the host (approx.\ 120 frames/s with Cython wrapper over 1Gb Ethernet) used for monitoring and drop detection.
            \item \textbf{Recording mode:} high-rate capture into the camera buffer (capable of a maximum of 200000 frames/s) used for saving the high-speed clip once a drop is confirmed.
        \end{itemize}

        HSC\_OPCUA uses the live view to run the detection algorithm and to check the field of view. When detection criteria are met, it commands the camera to record in the high-speed recording mode.
        Two detection methods are implemented:
        \begin{enumerate}
            \item \textbf{YOLO (You Only Look Once)} — provides the best detection accuracy and bounding-box localization but is GPU-intensive.
            \item \textbf{Consecutive frame differencing} — a lightweight fallback used when YOLO cannot run at the required real-time rate due to GPU bottlenecks.
        \end{enumerate}
        YOLO is preferred; however, in practice, the system often falls back to frame differencing due to data transfer bottlenecks.
        After detection, the drop's bounding box (x, y coordinates) is computed. Recording is triggered only if the bounding box indicates the drop is fully inside the camera's field of view. Recording stops when the drop is no longer fully contained within the field of view.

    \subsection{Programmable Logic Controller (PLC)} \label{sec:appendix_PLC}
    \addcontentsline{toc}{subsection}{Programmable logic controller (PLC)}
        The PLC is the experiment sequencer and supervisory node. It interfaces with the pump, any window/actuator hardware, and HSC\_OPCUA. PLC programming and orchestration are implemented using CODESYS and Node-RED.
        Key Controller behaviors:
        \begin{itemize}
            \item \textbf{Experiment sequencing:} reads the experiment list, sets tilt angles, and triggers pump step profiles according to fluid and needle parameters.
            \item \textbf{Synchronization:} continuously monitors shared variables exposed by HSC\_OPCUA (via OPC UA). The Controller waits for the camera to finish recording before advancing to the next experiment step, ensuring no overlapping recordings.
            \item \textbf{Connection supervision:} to avoid resource leaks or stale sessions, the Controller resets the camera connection if it detects continuous inactivity or if a connection has been open for longer than 10 minutes. This prevents excessive open connections and helps recover from unexpected states.
        \end{itemize}

    \subsection{Communication and Synchronization} \label{sec:appendix_OPCUA}
    \addcontentsline{toc}{subsection}{Communication and Synchronization}
        OPC UA is the communication backbone between the Controller and HSC\_OPCUA. The protocol is used for:
        \begin{itemize}
            \item Exchanging the experiment state and control flags (e.g., camera\_online, and camera\_busy).
            \item Notifying the Controller when recording is completed, and new video files are available.
            \item Coordinating safe handover so the camera records one drop at a time, and experiment steps do not overlap.
        \end{itemize}

        This separation of responsibilities and the explicit synchronization via OPC UA ensure deterministic sequencing and prevent “mix-and-match” behavior between controller commands and camera recordings.

\section{The surface area change}\label{app:Surfa}
    The friction per unit length of the advancing and receding contact lines can be expressed as $f_a = \gamma(\cos \theta_0 - \cos \theta_a)$ and $f_r = \gamma(\cos \theta_r - \cos \theta_0)$, where $\theta_0$ is the equilibrium contact angle. Viscous dissipation near the contact line causes the advancing contact angle to increase and the receding contact angle to decrease with velocity \cite{Voinov1976,RevModPhys.57.827,Snoeijer2013MovingCL}.
    To estimate the capillary force associated with drop elongation, we model the drop as a half-ellipsoid, an approximation valid at small capillary numbers \cite{PhysRevLett.87.036102}. For a prolate half-ellipsoid with $w/2 = h$ and $d/2 > w/2$, the volume is $V = \frac{1}{12}\pi w^2 d$, and the surface area is well approximated by

    \begin{equation}
        S = \pi h^2 \left(1 + \frac{d}{w\cdot e} \sin^{-1} e\right),
    \end{equation}

    where $e = \sqrt{1 - w^2/d^2}$ is the eccentricity. Imposing constant volume, $w^2 = 12V/(\pi d)$, the eccentricity and surface area can be written explicitly as functions of $d$ alone.

    The capillary force required to stretch the drop along $d$ is then $F = \gamma \nicefrac{\text{d}S}{\text{d}d}$. Since both $S$ and $e$ depend on $d$, the derivative is evaluated numerically.

\section{Preparation of SNF Coatings on Silicon Wafers}\label{sec:appendix_superhydrophobic}
    A multistep cleaning and functionalisation procedure was performed on silicon wafers to obtain a superhydrophobic surface. First, the wafers were cleaned in an ultrasonic bath sequentially using toluene, ethanol, and acetone for 5 minutes each. After solvent cleaning, the wafers were dried for one hour at $40^{\circ}C$ in a vacuum drying oven to remove any residual solvents.
    Surface activation was subsequently carried out by plasma treatment at 40\% power for two minutes. Immediately afterwards, the wafers were immersed in a silanisation solution consisting of 100 ml of toluene containing 172 ppm of water and 0.2 ml of trichloromethylsilane. The reaction was then left to proceed for seven hours under ambient conditions to allow a silane-based interfacial layer to form.
    After silanisation, the wafers were rinsed thoroughly with hexane and dried for one hour at $40^{\circ}C$ in a vacuum oven. A second plasma treatment was then applied under identical conditions (40\% power for 2 minutes) to further activate the surface in preparation for subsequent functionalisation.
    Next, the wafers were immersed in a solution of 100 ml of hexane containing 100 $\mu l$ of trichloroperfluorodecylsilane in order to introduce a fluorinated, low-surface-energy coating. After functionalisation, the wafers were removed from the solution, rinsed with hexane to eliminate any unreacted silane species, and then dried for one hour at $40^{\circ}C$ in a vacuum drying oven.
    This sequential silanisation strategy yielded fluorinated surfaces with enhanced hydrophobicity, which are suitable for superhydrophobic performance studies.

\section{Unit Propagation}
\label{sec:appendix:units}
\begin{figure*}[t]
    \centering
    \includegraphics[width=\textwidth]{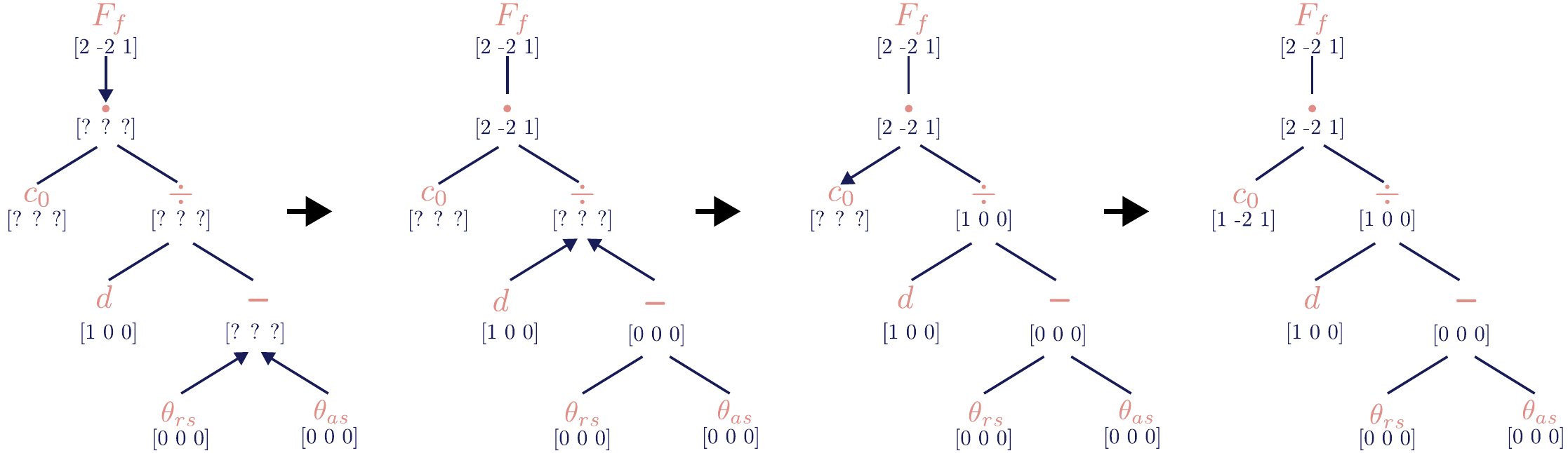}
    \caption{\sl Unit propagation in a syntax tree. The units of the variables [$m$ $sec$ $kg$] are predefined. The arrows in the syntax tree define which nodes are used to update a node. We repeat the unit propagation until all nodes have a unit, an error occurs, or there are no changes in the tree.}
\label{fig:unit_propergation}
\end{figure*}

In the following, we describe how we check for unit consistency. Our approach is inspired by Reissmann et al.\cite{reissmann_constraining_2025}, which utilizes the unit constraint to guide their genetic search.
We represent units in an array notation of the five basic units [$\textit{Meter,  Second, Kilogram, Tesla, Volt}$], where the number in the array is the exponent of the SI base units. The unit of force, Newton, can be represented as $N = [m^1, s^{-2}, kg^1, T^0, V^0] = [1, -2, 1, 0, 0] $.

 Each node in the syntax tree has a unit array to represent the units for that node. For variables where the units are given, we initialize them with the corresponding value. For all other nodes, the array is initialized with the node symbol as a string. Two functions handle the propagation of units: $\textit{Propagate}$ and $\textit{Update}$. \Cref{fig:unit_propergation} shows an example for the unit propagation.
The $\textit{Propagate}$ function is defined for each operator ( $Plus$, $Minus$,\dots), and its behavior depends on which adjacent node is calling it. An overview is given in \cref{tab:behaviour_of_node_typ}. The second method, $\textit{Update}$, handles updating the unit array of the current node. For each index, the entries from the propagated unit array are compared with the node unit. There are three different cases to distinguish:
\begin{itemize}
    \item[1.] When both entries are strings, the propagated one is used for the update.
     \item[2.] If one of the entries is a number, the number is used.
 \item[3.] If both entries are numbers and are different, a $\textit{UnitError}$ is raised. If they are the same, no change is needed.
\end{itemize}

We call the $\textit{Propagate}$ method recursively from the root node towards the leaf nodes in a loop as long as the unit vector in the syntax tree changes or a $\textit{UnitError}$ is raised.

\begin{table} [t!]
\caption{\sl The unit propagation behavior of a node type depends on the caller node. $p$, $c_0$, and $c_1$ are the elements of the unit array of the parent/child nodes at index $i$. $u$ is the element of the unit array of the node at index $i$.  The  $==$ means the units of both sides must be equal. If one of them is a number, the number is returned. For the power operator, we evaluate the subtree of $c_1$ and use the first element of the result as $c_1$. If one of the elements of an operation is a string, a string is returned e.g,. $1 + "c_0"$ is returned as $"1 + c_0"$.}
\label{tab:behaviour_of_node_typ}
\centering
\footnotesize
\begin{tabularx}{\linewidth}{XYYY}
\toprule
Ops & \multicolumn{3}{c}{Caller}  \\
 & \makecell[c]{Parent ($p$)} & \makecell[c]{Child 0} & \makecell[c]{Child 1}  \\
 & \makecell[c]{($p$)} &  \makecell[c]{($c_0$)} & \makecell[c]{($c_1$)} \\
\midrule
Plus & $c_0 == c_1$ & $p == c_1$ & $p == c_0$   \\
Minus & $c_0 == c_1$ & $p == c_1$ & $c_0 == p$ \\
Product    & $c_0 + c_1$ & $p - c_1$ & $p - c_0$ \\
Division & $c_0 - c_1$ & $p + c_1$ & $c_0 - p$ \\
Power & $c_0 \cdot c_1$ & $p / c_1 $ & $0$ \\
Logarithm & $0$ & $0$&  N/A\\
Sine & $0$ & 0 &N/A\\
 Constant & $u$  & N/A&N/A \\
 Variable & $u$ & N/A&N/A\\
 Y & N/A & $u$ & N/A \\
 \bottomrule
\end{tabularx}
\end{table}

\section{Mean Error over all Data Sets (extended)}
An extended version of  \cref{tab:results_acc_cross_validation} is given in \cref{tab:results_acc_cross_validation_long}.

{

\begin{table*}[ht]
 \caption{\sl \textit{MAE} and \textit{$R^2$} of the best equations found during the equation discovery with only one free constant $c$. For comparison, we also add the previous suggested equations (\cref{equ:xiaomei} Rank \textit{MAE} 3  \cite{Li_2023},  \cref{equ:McHaleFriction} Rank \textit{MAE} 75 \cite{ljbc-k193}, and \cref{equ:Furmidge} Rank \textit{MAE} 76 \cite{tadmor2021open,furmidge1962studies,kawasaki1960study}). \Cref{equ:xiaomei}  uses two constants. For better readability, we formatted the equations and manually removed duplicates missed by the automated removal with SymPy. Note that some equations are mathematically distinct but equivalent under constant fitting (e.g., $c \cdot w =  \frac{w}{c'} $). We use ``$\dots \dots$'' if we skipped equations.
The symbols in the equations are $d$ length of drop, $w$ width of drop, $\theta_{a}$ advancing angle, $\theta_{r}$ receding angle, $\theta_{m}$ angle at the middle of drop,  $v$ velocity of the drop, $\beta$ friction coefficient, $\eta$ viscosity of liquid, $y_c$ height from the surface to the center of mass of the drop.
    }
    \label{tab:results_acc_cross_validation_long}
    \centering
    \scriptsize
  \renewcommand{\arraystretch}{1.8}
    \centering
\begin{tabularx}{\linewidth}{lRRR|RRR|R}
\toprule
& \multicolumn{3}{c}{\textit{MAE} $[N]$} & \multicolumn{3}{c}{$R^2$}  & $\Delta F_f [N]$\\
Equation  & Fold mean test  &  Train all  &  Rank  &    Fold mean test   &  Train all   &  Rank   \\
  &   $10^{-6}$  &   $10^{-6}$  &    &    &    &  & $10^{-6}$ \\
  \midrule \\
$ \displaystyle c \cdot \frac{d}{w}  $  &  9.3  &  9\phantom{.0}  &  1  &  0.29 &  0.4\phantom{0} &  1  &  1.3 \\
$ \displaystyle c \cdot \frac{d}{ \theta_{r}  y_c} $  &  9.5  &  9.2  &  2  &  0.16 &  0.27 &  4  &  4.7 \\
$ \displaystyle c + \beta  w  \eta  U  $  &  9.6  &  9.3  &  3  &  -1.44 &  -1.05 &  97  &  1.6  \\
$ \displaystyle c \cdot \frac{ d}{\theta_{r}} $  &  10.1  &  9.8  &  4  &  0.09 &  0.24 &  7  &  2.9  \\
$  c \cdot d^{2} $  &  10.1  &  9.8  &  5  &  -0.36 &  0\phantom{.00} &  27  &  1.5  \\
$ \displaystyle c \cdot \frac{ d \sin{\left(\theta_{r} \right)}}{\theta_{r}} $  &  10.2  &  9.9  &  6  &  -0.56  &  -0.19  &  45  &  3\phantom{.0}  \\
$ \displaystyle c \cdot \frac{ d^{2}}{\log{\left(\theta_{a} \right)}} $  &  10.3  &  10\phantom{.0}  &  7  &  -0.5  &  -0.12  &  36  &  1.8  \\
$ \displaystyle c \cdot \theta_{a} d^{2} $  &  10.5  &  10.2  &  8  &  -0.4  &  -0.02  &  29  &  2.6  \\
$ c \cdot \sin{\left(\theta_{mid} \theta_{rs} \right)} $  &  10.7  &  10.5  &  9  &  -0.01  &  0.07  &  18  &  8.1  \\
\dots \dots \\
$ \displaystyle c \cdot \frac{d^{2} w}{y_c} $  &  12.2  &  11.8  &  26  &  -0.34  &  0.01 &  25  &  4.2  \\
\dots \dots \\
$ \displaystyle c \cdot  \frac{ y_c}{\theta_{m}^{2}} $  &  13.6  &  12.7  &  40  &  0.16  &  0.27  &  3  &  7.3  \\
$ \displaystyle c \cdot \frac{1}{w} $  &  13.7  &  12.9  &  41  &  0.24  &  0.33  &  2  &  1.1  \\
\dots \dots \\
$ \displaystyle c \cdot  \frac{ d w}{\log{\left(\theta_{r} \right)}} $  &  13.9  &  12.9  &  45  &  -0.5  &  -0.26  &  55  &  1.9  \\
\dots \dots \\
$ c \cdot w \left(\theta_{a} - \theta_{r}\right) \cdot \sin{\left(\displaystyle\frac{\theta_{a}}{2} + \displaystyle\frac{\theta_{r}}{2} \right)} $  &  14.7  &  14.2  &  75  &  -26.96  &  -26.49  &  135  &  16.0  \\
 $c \cdot w \cdot (\cos \theta_{r} - \cos \theta_{a})$   &  14.8  &  14.3  &  76  &  -26.94  &  -26.47  &  133  &  15.8  \\
\dots \dots \\
$ c $  &  20.1  &  18.9  &  118  &  -0.13  &  0\phantom{.0}  &  28  &  0\phantom{.0}  \\

\bottomrule
\end{tabularx}
\end{table*}
}
\newpage
\section{Evaluations of the Best Equations}
\begin{figure*}[t]
\centering
\includegraphics[height=0.9\textheight]{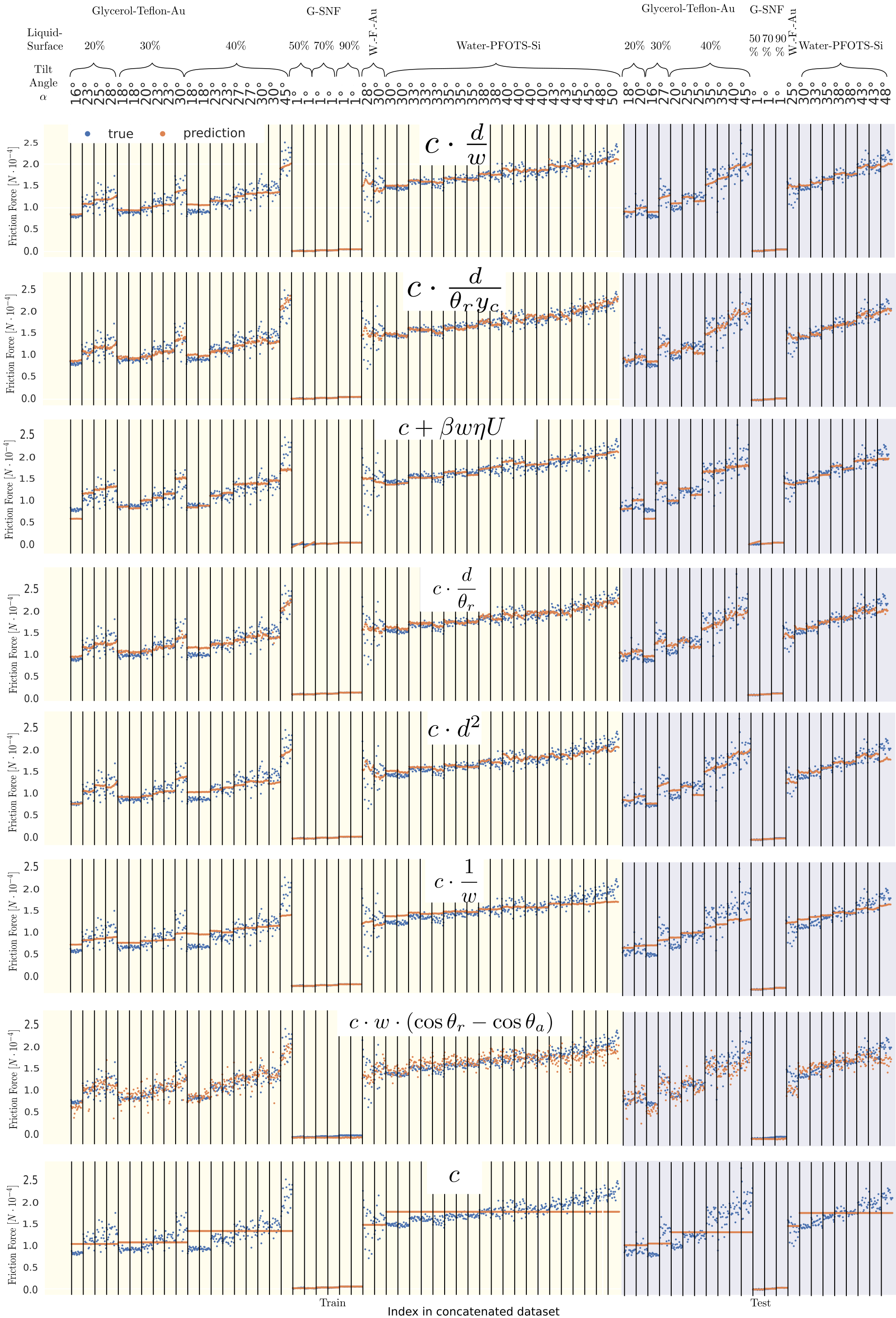}
\caption{\sl Visualization of the data sets with the results of the equations and the measured $F_f$. For each data set, we visualize 20 equidistant data points. W.-F.-Au stands for Water-Fthiols-Au and G-SNF for Glycerol-SNF.}
\label{Fig:prediction_equations_and_dataset}
\end{figure*}

\Cref{Fig:prediction_equations_and_dataset} shows a visualization of evaluating the best equations and the measured $F_f$.

\end{document}